\documentclass[lettersize,journal]{IEEEtran}

\usepackage{amsmath,amssymb,amsfonts,bm}
\usepackage{array,booktabs,multirow,makecell,longtable,tabularx,adjustbox,ragged2e}
\setcellgapes{3pt}

\usepackage{graphicx}
\usepackage[caption=false,font=normalsize,labelfont=sf,textfont=sf]{subfig}
\usepackage{stfloats}

\usepackage{algorithm,algorithmic}

\usepackage[justification=centering]{caption}
\usepackage[utf8]{inputenc}

\usepackage{cite}
\usepackage{tabularx} 
\usepackage{xcolor}
\usepackage{url}
\usepackage{verbatim}
\usepackage{ragged2e}
\usepackage{changepage}
\usepackage{pifont}

\usepackage[colorlinks=true,linkcolor=blue,citecolor=blue,urlcolor=blue]{hyperref}

\begin{document}

\title{Toward Wireless Foundation Models: Architecture, Training Pipeline, and Case Study}

\author{Feibo Jiang, \textit{Senior Member, IEEE}, Chaofan Shen, Li Dong, Kezhi Wang, \textit{Senior Member, IEEE}, Cunhua Pan, \textit{Senior Member, IEEE}, Xianbin Wang,
\textit{Fellow, IEEE}, and Jiangzhou Wang, \textit{Fellow, IEEE}.

\thanks{Feibo Jiang (jiangfb@hunnu.edu.cn) is with Hunan Provincial Key Laboratory of Intelligent Computing and Language Information Processing, Hunan Normal University, Changsha, China.}
\thanks{Chaofan Shen (shenchaofan24@hunnu.edu.cn) is with Hunan Provincial Key Laboratory of Intelligent Computing and Language Information Processing, Hunan Normal University, Changsha, China.}

\thanks{Li Dong (Dlj2017@hunnu.edu.cn) is with Key Laboratory of Hunan Province for New Retail Virtual Reality Technology, Hunan University of Technology and Business, Changsha, China.}

\thanks{Kezhi Wang (Kezhi.Wang@brunel.ac.uk) is with the Department of Computer Science, Brunel University London, UK.}

\thanks{Cunhua Pan (cpan@seu.edu.cn) is with the National Mobile Communications Research Laboratory, Southeast University, China.}

\thanks{Xianbin Wang (xianbin.wang@uwo.ca) is with the Department of Electrical
and Computer Engineering, Western University, Canada.}

\thanks{Jiangzhou Wang (j.z.wang@seu.edu.cn) is with the National Mobile Communications
	Research Laboratory, Southeast University, Nanjing, China, and
	also with the Purple Mountain Laboratories,  China.}
}

\maketitle

\begin{abstract}
Driven by the intelligentization of 6G networks, Wireless Foundation Models (WFMs) \textcolor{black}{have} become a new paradigm of future networks by establishing unified representations for heterogeneous communication and sensing data, while supporting multimodal inputs, multi-task learning, and cross-scenario generalization. However, the development of WFMs still faces three key challenges: data modality heterogeneity, diverse task modeling, and cross-scenario adaptation. To address these challenges, this paper proposes a design framework for WFMs. First, a collaborative data engine integrating real-world and synthetic data is constructed, where multi-source heterogeneous data are uniformly preprocessed in terms of data consistency, quality control, and metadata organization. Second, multimodal encoders and fusion modules are designed to map multimodal inputs into a unified shared representation space, thereby enabling cross-modal information interaction. Furthermore, a shared backbone network with multi-task output heads is developed to jointly support general feature modeling and multi-task learning based on unified representation learning. Finally, a multi-stage training pipeline is proposed, in which pre-training, fine-tuning, and alignment are sequentially performed to guide the model toward general wireless representation learning, task capability construction, and dynamic environment calibration. We further conduct experimental validation using an integrated sensing and communication (ISAC) foundation model as a case study, demonstrating the effectiveness and robustness of the proposed framework.
\end{abstract}

\begin{IEEEkeywords}
6G, ISAC, wireless foundation models, large models.
\end{IEEEkeywords}

\section{Introduction}

With the rapid development of 6G networks, future wireless networks are evolving from traditional communication systems centered on connectivity services into integrated information infrastructures that deeply incorporate communication, sensing, computing, and AI capabilities \cite{8705931}. In particular, in integrated sensing and communication (ISAC) scenarios, communication link states, environmental geometric structures, target motion characteristics, and sensing signals are tightly coupled \cite{wei2023integrated}. As a result, intelligent wireless models are required not only to characterize channel and network states, but also to understand the intrinsic relationships among the physical environment, sensing objects, and task objectives \cite{wen2024survey}. Therefore, constructing a unified framework that supports multimodal representation learning, multi-task collaborative modeling, and cross-scenario continual adaptation for ISAC tasks has become a critical issue in 6G networks \cite{liu2022integrated}.

Although AI techniques have achieved remarkable progress in diverse wireless communication tasks such as beam prediction, blockage detection, channel modeling, localization and sensing, and resource optimization, most existing studies remain at the stage of task-specific and scenario-specific modeling \cite{fabiani2024multi,11686051}. These methods typically design independent models for individual task objectives and rely on fixed data modalities, scenario conditions, and deployment environments. Consequently, different tasks lack a unified representation space, different modalities lack effective information collaboration, and stable knowledge transfer across scenarios remains difficult. This leads to frequent model reconstruction, repeated training, and scenario-level parameter tuning, making it difficult to satisfy the requirements of 6G networks for multimodal fusion, multi-task collaboration, and cross-scenario generalization.

In recent years, foundation models have demonstrated strong transfer and adaptation capabilities in fields such as natural language processing and computer vision. Their key strength lies in learning generalizable, transferable, and reusable representations through large-scale pre-training, followed by efficient parameter fine-tuning for rapid adaptation to downstream tasks \cite{radford2021learning}. This paradigm provides a new perspective for wireless intelligence, namely learning unified wireless representations from large-scale communication, sensing, and network-state data to support heterogeneous modality inputs, diverse task outputs, and cross-scenario deployment requirements \cite{liu2025wifo,yazdnian2026multi}. However, wireless data are inherently affected by propagation environments, channel dynamics, spectrum resources, and other system-specific factors. Therefore, the design principles of general-purpose foundation models cannot be directly applied to wireless systems. Building Wireless Foundation Models (WFMs) still requires the redesign of data representation, model architecture, and training-adaptation mechanisms according to wireless data structures, task relationships, and dynamic environments. In particular, three major challenges need to be addressed to realize WFMs.

\subsubsection{Data Modality Heterogeneity}

Wireless networks involve a wide range of data sources, including communication signals, sensing information, network states, service requirements, and environmental contexts. These data exhibit significant differences in dimensional structures, sampling mechanisms, physical meanings, and statistical distributions, while natural consistency among different data sources is often absent. Therefore, how to uniformly organize, standardize, and learn shared representations from multi-source heterogeneous data is the first fundamental issue that WFMs need to address.

\subsubsection{Diverse Task Modeling}

Wireless networks involve a wide range of tasks, including communication-oriented tasks such as channel understanding, link prediction, resource management, and network optimization, as well as sensing- and control-oriented tasks such as state recognition, anomaly detection, and decision-making. These tasks differ substantially in input formats, output granularity, optimization objectives, and evaluation metrics. Therefore, how to balance general representation capability with task-specific modeling within a unified model architecture constitutes the second key challenge for WFMs.

\subsubsection{Cross-Scenario Adaptation}

Wireless networks are inherently dynamic and scenario-dependent. Models deployed across different frequency bands, topological structures, device types, service loads, and propagation environments are likely to suffer from distribution shifts. Even when a model possesses a unified representation capability, it still needs to address knowledge transfer, representation preservation, and stable adaptation in new scenarios \cite{vandeven2024continual}. Therefore, improving cross-scenario generalization and enabling continual adaptation under changing environments constitute the third core challenge for practical deployment of WFMs.

To address the aforementioned challenges, this paper proposes a systematic design framework for WFMs, covering three key aspects: data engine, model architecture, and training pipeline. Furthermore, we develop an ISAC foundation model case study and conduct experimental validation. The main contributions of this paper are summarized as follows:
\setcounter{subsubsection}{0}
\subsubsection{Heterogeneity-Aware Data Representation}

We propose a heterogeneity-aware data representation framework for WFMs. This framework jointly organizes real-world and synthetic data to establish a standardized data processing workflow from the perspectives of data consistency, quality control, and metadata organization. On this basis, multimodal encoders and fusion modules are employed to map multi-source heterogeneous inputs into a shared representation space, thereby providing a unified data interface and representation basis for subsequent shared modeling and task adaptation.

\subsubsection{Diversity-Aware Task Modeling}

We design a unified model architecture consisting of a shared backbone network and task-specific output heads. The architecture learns general high-level wireless feature representations through the shared backbone network, while adapting to different communication, sensing, and decision-making tasks through multi-task output heads. In this way, it achieves a balance between general feature modeling and task-specific expression. Compared with conventional task-specific models, this architecture can support multiple types of task modeling in a unified model structure, reduce the cost of repeated model development, and enhance knowledge sharing and reasoning capability across tasks.

\subsubsection{Scenario-Aware Adaptive Training}

We propose a multi-stage training pipeline consisting of pre-training, fine-tuning, and alignment. This training strategy first learns general wireless representations through pre-training, then adapts the model to specific tasks through task fine-tuning. Finally, through dynamic environment alignment, the model improves its cross-task transfer capability and cross-scenario generalization under parameter-efficient updating and knowledge preservation constraints.

The remainder of this paper is organized as follows. Section II reviews related studies on WFMs. Section III introduces the data engine, model architecture, and training pipeline of the proposed WFM. Section IV presents the ISAC foundation model case study. Section V reports the experimental results. Finally, Section VI concludes this paper.

\section{Related Work}

Existing studies on foundation models in wireless communications can be broadly classified into three categories. The first category leverages fine-tuned Large Language Models (LLMs) to solve communication tasks. The second category integrates communication knowledge with LLMs to construct domain-specific knowledge question-answering systems for communications. The third category draws inspiration from the training paradigm of LLMs and trains WFMs based on wireless signals, sensing data, and network states.

\subsection{LLM-Enabled Communications}

Liu \emph{et al.} proposed LLM4CP, which adapts a pre-trained LLM to the channel prediction task and performs future channel prediction while freezing most of the LLM parameters \cite{liu2024llm4cp}. Sheng \emph{et al.} formulated millimeter-wave beam prediction as a time-series forecasting problem, and enabled the LLM to process historical observations through a trainable tokenizer and a Prompt-as-Prefix mechanism, thereby predicting the future optimal beam \cite{sheng2024beamllm}. Zheng \emph{et al.} proposed an LLM-enabled multi-task physical-layer network, in which the same LLM is adapted to tasks such as precoding, signal detection, and channel prediction, with the aim of reducing the overhead of training separate models for different tasks \cite{zheng2024llmphy}. \textcolor{black}{Jiang \emph{et al.} further investigated SLM-, LLM-, and Agentic-AI-based wireless system optimization, highlighting the potential of lightweight and agentic models for adaptive wireless intelligence \cite{jiang2026slm}.} Overall, these studies demonstrate the potential of LLMs in wireless sequence modeling and multi-task adaptation. Nevertheless, their core idea still lies in transforming wireless data into representations that can be understood by LLMs.

\subsection{Language Foundation Models for Communications}

Zou \emph{et al.} proposed the TelecomGPT framework, which enables general-purpose LLMs to better perform communication question answering, technical document understanding, code generation, and standard analysis through communication-domain continual pre-training, instruction fine-tuning, and alignment optimization \cite{zou2024telecomgpt}. Maatouk \emph{et al.} constructed the TeleQnA dataset, a large-scale question-answering benchmark designed for communication standards, protocol concepts, and telecommunications knowledge, to evaluate the communication knowledge understanding capability of LLMs \cite{maatouk2023teleqna}. Yilma \emph{et al.} proposed the TelecomRAG framework, which applies retrieval-augmented generation to standard documents such as 3GPP Release 16 and Release 18, thereby improving the accuracy and traceability of communication standard question answering \cite{yilma2024telecomrag}. Overall, this line of work mainly enhances the ability of LLMs to understand communication-related textual knowledge, protocol standards, and operational semantics, while the inputs are still largely limited to documents, logs, configuration files, and question-answering texts.

\subsection{Wireless Foundation Models}

Alikhani \emph{et al.} proposed the Large Wireless Model (LWM), a task-agnostic foundation model that learns general channel embeddings via self-supervised pre-training and transfers them to communication and sensing tasks \cite{alikhani2024lwm}. Zhou \emph{et al.} proposed SpectrumFM, which learns in-phase/quadrature (IQ) spectrum representations through masked reconstruction and next-slot prediction, and adapts them to modulation recognition, spectrum sensing, and anomaly detection \cite{zhou2025spectrumfm}. Aboulfotouh \emph{et al.} developed 6G WavesFM, integrating a shared Vision Transformer (ViT) backbone, task-specific multi-layer perceptron (MLP) heads, and low-rank adaptation (LoRA) to process spectrograms, channel state information (CSI), and IQ/OFDM resource grids \cite{aboulfotouh2025wavesfm}. \textcolor{black}{Recent studies have also explored multimodal and lightweight token-based wireless models. TokenCom focuses on multimodal and multitask token communications, while FlashSAM investigates lightweight visual token processing for multi-UAV token communication \cite{jiang2026tokencom,jiang2026flashsam}.} Overall, existing WFMs have started learning transferable representations from wireless data, including channels, spectra, CSI, and IQ signals\textcolor{black}{, as well as multimodal token representations}, showing initial multi-task transfer capabilities.

\section{Design Principles}

\begin{figure}[!t]
    \centering
    \includegraphics[width=\columnwidth]{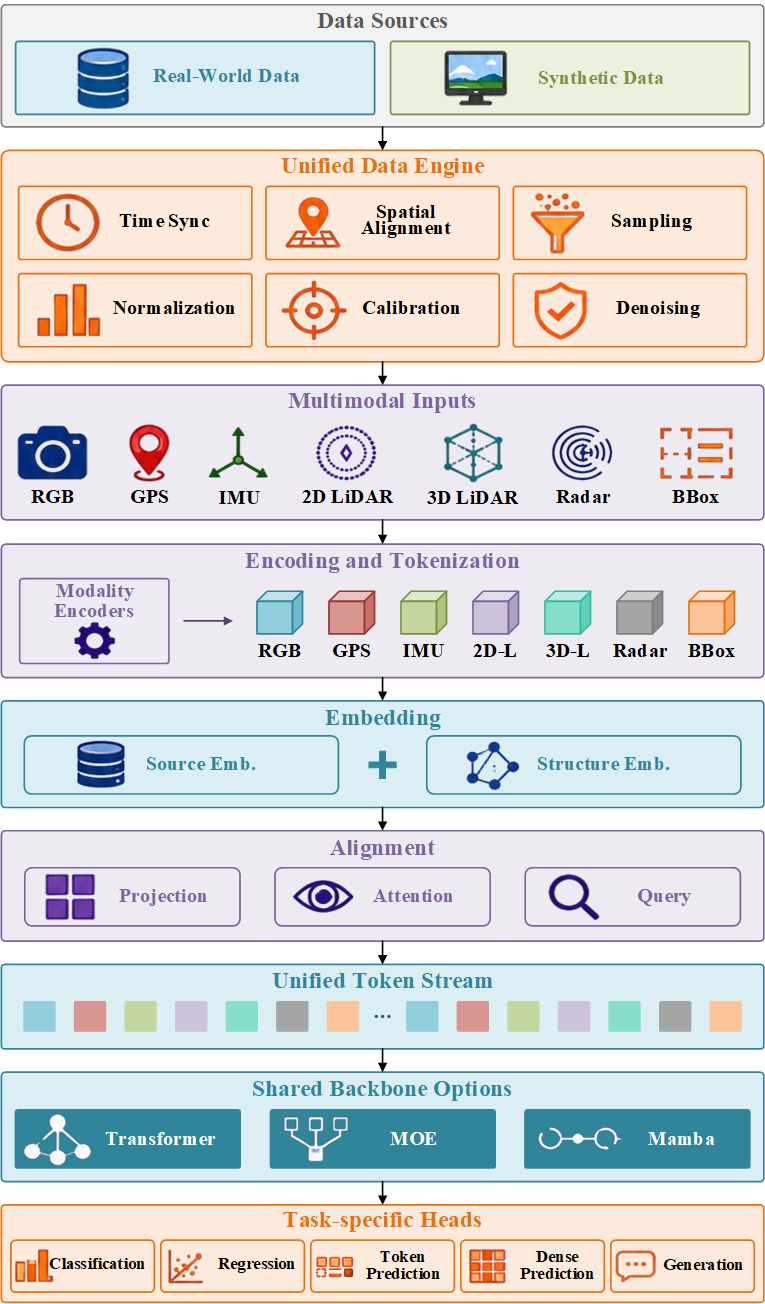}
    \caption{Design framework of wireless foundation models.}
    \label{fig:design_principles_overview}
\end{figure}

WFMs aim to establish a general modeling framework that can be reused across multi-source data, diverse tasks, and heterogeneous scenarios. Through large-scale data pre-training, unified representation learning, and flexible task adaptation, they are expected to learn wireless communication knowledge that is transferable, composable, and scalable \cite{liu2025wifo}. This section systematically summarizes the general design framework of WFMs from five aspects: data engine, multimodal encoding and fusion, shared backbone network, multi-task output heads, and training pipeline, as illustrated in Fig.~\ref{fig:design_principles_overview}.

\subsection{Data Engine}

The data engine serves as the foundation of WFMs. It should integrate real-world and synthetic data to construct a large-scale unified data system \cite{alikhani2024lwm}. Real-world data are mainly collected from practical communication systems, experimental testbeds, channel measurements, edge-device observations, and public wireless datasets, which can reflect noise, hardware impairments, dynamic environments, and other non-ideal factors. Synthetic data are mainly generated from communication simulators, channel models, ray-tracing platforms, digital-twin environments, and network-level simulation tools, offering advantages such as strong controllability, low cost, and broad scenario coverage. After real-world and synthetic data are integrated by the data engine, a unified dataset $\mathcal{D}$ for training WFMs can be formulated as
\begin{equation}
    \mathcal{D}
    =
    \left\{
    \left(
    X_i, Y_i, M_i
    \right)
    \right\}_{i=1}^{N},
\end{equation}
where $X_i$ denotes the multi-source input of the $i$-th instance, $Y_i$ denotes the corresponding task label or supervision signal, and $M_i$ represents the associated metadata. The metadata may include collection time, scenario identifiers, device configurations, network states, channel conditions, sampling parameters, annotation sources, and system states. The introduction of metadata facilitates data tracing, scenario partitioning, and cross-scenario generalization analysis.

For WFMs, the input of the $i$-th instance can be abstracted as a heterogeneous input set composed of multi-source and multimodal data:
\begin{equation}
X_i=\left\{x_i^{(1)},x_i^{(2)},\ldots,x_i^{(K)}\right\},
\end{equation}
where $K$ denotes the number of input sources, and $x_i^{(k)}$ represents the data corresponding to the $k$-th input source or modality. Here, an input unit may originate from different data sources or correspond to different data modalities.

Since different data sources may vary in sampling time, spatial reference frames, data granularity, and statistical distributions, the data engine needs to perform unified alignment and standardization. Specifically, temporal synchronization should be conducted to match observations associated with the same event, scenario, or communication state. Spatial coordinate alignment should be used to transform data from different devices or sensors into a common reference frame. In addition, operations such as sampling-rate adjustment, scale normalization, frequency calibration, phase compensation, temporal interpolation, and noise suppression should be employed to reduce distribution discrepancies and representation inconsistencies among different data sources, thereby providing a reliable data foundation for subsequent unified modeling.

Moreover, the unified data engine should support label construction for different tasks. For the $t$-th task, its label can be generated from the unified annotation space and metadata as follows:
\begin{equation}
y_i^{(t)} = A_t\!\left(Y_i, M_i\right),
\end{equation}
where $A_t(\cdot)$ denotes the label extraction or label generation function for task $t$. This design enables the same data engine to support multiple downstream tasks without reconstructing an independent dataset for each task.

\subsection{Multimodal Encoding and Fusion}

\subsubsection{Encoding}

The inputs of WFMs are typically highly heterogeneous, with different data sources varying in structure, physical meaning, sampling mechanism, and statistical distribution. To enable unified processing by the shared backbone network, multi-source inputs need to be converted into unified token representations \cite{radford2021learning}. For the $k$-th input source, a modality encoder $E_k(\cdot)$ is first adopted to map the raw input into token-level feature representations:
\begin{equation}
f_i^{(k)} = E_k\!\left(x_i^{(k)}\right),
\end{equation}
where $E_k(\cdot)$ denotes the modality encoder corresponding to the $k$-th modality, and $f_i^{(k)}\in\mathbb{R}^{n_k\times d}$ represents the tokenized feature representation of this input source. Here, $n_k$ denotes the number of tokens generated by the $k$-th input source, and $d$ denotes the unified token feature dimension.

After tokenization, source information and structural information should be further injected into the token representations. Source embeddings are used to identify the data source or modality type to which each token belongs, enabling the model to distinguish the physical meanings and statistical characteristics of different input sources. Positional embeddings are used to encode the temporal, spatial, sequential, frequency-domain, or topological positions of tokens, allowing the model to capture structural relationships and contextual dependencies among different tokens. By combining these two types of embeddings, the model can simultaneously perceive the source attributes and structural positions of tokens, thereby forming a more comprehensive unified representation. Accordingly, the embedded token representation can be written as follows:
\begin{equation}
\bar{f}_i^{(k)} = f_i^{(k)} + e_k^{\mathrm{src}} + e_k^{\mathrm{pos}},
\end{equation}
where $e_k^{\mathrm{src}}$ denotes the source embedding of the $k$-th input source, and $e_k^{\mathrm{pos}}$ denotes the positional embedding used to encode temporal, spatial, sequential, frequency-domain, or topological structural information.

\subsubsection{Fusion}

After obtaining the embedded token representations, tokens from different input sources should be further organized into a unified shared representation space to enhance their semantic consistency, statistical compatibility, and cross-source information interaction. In general, cross-source representation modeling of embedded tokens can be implemented through the following three representative approaches.

\textbf{(1) Projection-Based Fusion}

This approach performs lightweight calibration of embedded tokens through a projection layer $P_k(\cdot)$:
\begin{equation}
T_i^{(k)} = P_k\!\left(\bar{f}_i^{(k)}\right),
\end{equation}
where $T_i^{(k)}\in\mathbb{R}^{n_k\times d}$ denotes the token representation of the $k$-th input source after projection, and $P_k(\cdot)$ denotes the projection function corresponding to this input source.

\textbf{(2) Attention-Based Fusion}

For the $k$-th input source, its attention-enhanced fused representation can be written as follows:
\begin{equation}
T_i^{(k)} = \mathrm{Attention}\!\left(\bar{f}_i^{(k)}W_Q,\bar{F}_iW_K,\bar{F}_iW_V\right),
\end{equation}
where
$\bar{F}_i = \left[\bar{f}_i^{(1)}; \bar{f}_i^{(2)}; \cdots; \bar{f}_i^{(K)}\right]$
denotes the cross-source context obtained by concatenating all embedded tokens.

\textbf{(3) Query-Based Fusion}

This approach introduces a set of learnable query tokens to extract compact representations from the embedded tokens. For the $k$-th input source, query-based fusion can be expressed as follows:
\begin{equation}
T_i^{(k)} = \mathrm{CrossAttn}\!\left(Q_f,\bar{f}_i^{(k)}\right),
\end{equation}
where $Q_f$ denotes the learnable query tokens, $\mathrm{CrossAttn}(\cdot)$ denotes the cross-attention operation, and $T_i^{(k)}$ represents the compact token representation after query-based fusion.

After any of the above fusion operations is completed, tokens from different input sources are organized into a unified representation space and form the corresponding aligned representations $T_i^{(k)}$. Subsequently, the aligned token sequences from all input sources are concatenated to construct a unified token stream $T_i\in\mathbb{R}^{N_i\times d}$.

\subsection{Shared Backbone Network}

The backbone network is the core component of a WFM. Its primary role is to perform contextual modeling, cross-source interaction, and high-level representation learning over the unified token stream. Given the token input $T_i$ of the $i$-th instance, the backbone network can be abstracted as follows:
\begin{equation}
H_i = F_{\mathrm{backbone}}(T_i;\Theta_b),
\end{equation}
where $F_{\mathrm{backbone}}(\cdot)$ denotes the shared backbone network, $\Theta_b$ represents the backbone parameters, and $H_i\in\mathbb{R}^{N_i\times d}$ denotes the token-level hidden representations produced by the backbone network. The backbone network can be constructed using the following representative architectures.

\subsubsection{Transformer Backbone}

Let $H_i^{(l-1)}$ denote the input to the $l$-th layer. The multi-head self-attention sublayer in a Transformer layer can be expressed as follows:
\begin{equation}
    Z_i^{(l)} =
    H_i^{(l-1)}
    +
    \mathrm{MHA}^{(l)}
    \left(
    \mathrm{LN}
    \left(
    H_i^{(l-1)}
    \right)
    \right),
\end{equation}
where $\mathrm{MHA}^{(l)}(\cdot)$ denotes the multi-head self-attention module in the $l$-th layer, and $\mathrm{LN}(\cdot)$ denotes layer normalization. Then, the feed-forward sublayer can be written as follows:
\begin{equation}
    H_i^{(l)} =
    Z_i^{(l)}
    +
    \mathrm{MLP}^{(l)}
    \left(
    \mathrm{LN}
    \left(
    Z_i^{(l)}
    \right)
    \right),
\end{equation}
where $\mathrm{MLP}^{(l)}(\cdot)$ denotes the feed-forward network in the $l$-th layer, and $H_i^{(l)}$ denotes the output of the $l$-th layer.

\subsubsection{MoE Backbone}

For larger or more complex WFMs, the backbone network can be further extended into a mixture-of-experts (MoE) structure. Let $Z_i^{(l)}$ denote the intermediate representation after the multi-head self-attention sublayer in the $l$-th layer. The MoE sublayer can be expressed as follows:
\begin{equation}
    H_i^{(l)}
    =
    Z_i^{(l)}
    +
    \sum_{e \in \mathcal{S}_i^{(l)}}
    g_e^{(l)}
    \left(
    \mathrm{LN}
    \left(
    Z_i^{(l)}
    \right)
    \right)
    E_e^{(l)}
    \left(
    \mathrm{LN}
    \left(
    Z_i^{(l)}
    \right)
    \right),
\end{equation}
where $E_e^{(l)}(\cdot)$ denotes the $e$-th expert network in the $l$-th layer, which is typically implemented by an MLP; $g_e^{(l)}(\cdot)$ denotes the weight assigned to the $e$-th expert by the gating network; and $\mathcal{S}_i^{(l)}$ denotes the set of experts activated by the current input. This set is usually obtained by selecting the experts with the top-$K$ gating weights, i.e.,
\begin{equation}
    \mathcal{S}_i^{(l)}
    =
    \mathrm{TopK}
    \left(
    G^{(l)}
    \left(
    \mathrm{LN}
    \left(
    Z_i^{(l)}
    \right)
    \right)
    \right),
\end{equation}
where $G^{(l)}(\cdot)$ denotes the gating network in the $l$-th layer, and $\mathrm{TopK}(\cdot)$ denotes the operation that selects the top-$K$ experts with the highest weights. Through this sparse expert activation mechanism, MoE can increase model capacity without significantly increasing the computational cost of each inference pass, thereby enhancing the capability of WFMs to handle complex scenarios, heterogeneous inputs, and multi-task structures.

\subsubsection{Mamba Backbone}

Let $H_i^{(l-1)}$ denote the input to the $l$-th Mamba module, where $H_{i,r}^{(l-1)}$ represents the input representation of the $r$-th token. The output of the Mamba module is denoted by $H_i^{(l)}$, where $H_{i,r}^{(l)}$ represents the output representation of the $r$-th token. The $l$-th Mamba module can be abstracted as follows:
\begin{equation}
s_{i,r}^{(l)} = A_{i,r}^{(l)} s_{i,r-1}^{(l)} + B_{i,r}^{(l)} H_{i,r}^{(l-1)},
\end{equation}
\begin{equation}
H_{i,r}^{(l)} = C_{i,r}^{(l)} s_{i,r}^{(l)} + D_{i,r}^{(l)} H_{i,r}^{(l-1)},
\end{equation}
where $s_{i,r}^{(l)}$ denotes the state representation corresponding to the $r$-th token in the $l$-th layer, $s_{i,r-1}^{(l)}$ denotes the state representation corresponding to the previous token, and $A_{i,r}^{(l)}$, $B_{i,r}^{(l)}$, $C_{i,r}^{(l)}$, and $D_{i,r}^{(l)}$ denote input-dependent selective state-space parameters.

Therefore, the $L$-layer backbone network can adopt various forms according to practical requirements, including Transformer, MoE, Mamba \cite{gu2023mamba}, and their hybrid architectures. Its unified representation process can be written as follows:
\begin{equation}
T_i  \rightarrow H_i^{(1)} \rightarrow \cdots \rightarrow H_i^{(L)} = H_i.
\end{equation}

\subsection{Multi-Task Output Heads}

The output layers are placed after the backbone network. Their role is to transform the token-level representations $H_i\in\mathbb{R}^{N_i\times d}$ produced by the backbone network into final task-specific results according to different task requirements. Based on output granularity and task form, the output heads in WFMs can be categorized into five types: instance-level classification heads, instance-level regression heads, token-level prediction heads, dense prediction heads, and generative output heads.

\subsubsection{Instance-Level Classification Head}

The instance-level classification head $H_{\mathrm{cls}}^{(t)}(\cdot)$ is suitable for tasks that assign a discrete class label to an input instance. Its prediction process can be expressed as follows:
\begin{equation}
    p_i^{(t)}
    =
    \mathrm{Softmax}
    \left(
    H_{\mathrm{cls}}^{(t)}
    \left(
    \mathrm{Pool}^{(t)}(H_i)
    \right)
    \right),
\end{equation}
where $\mathrm{Pool}^{(t)}(\cdot)$ denotes the task-specific pooling operation, $H_{\mathrm{cls}}^{(t)}(\cdot)$ denotes the classification head for the $t$-th task, and $p_i^{(t)} \in \mathbb{R}^{C_t}$ denotes the predicted probability distribution of instance $i$ over $C_t$ classes.

\subsubsection{Instance-Level Regression Head}

The instance-level regression head $H_{\mathrm{reg}}^{(t)}(\cdot)$ is suitable for tasks that output continuous variables for an input instance. Its output can be written as follows:
\begin{equation}
    \hat{y}_{i,\mathrm{reg}}^{(t)}
    =
    H_{\mathrm{reg}}^{(t)}
    \left(
    \mathrm{Pool}^{(t)}(H_i)
    \right),
\end{equation}
where $H_{\mathrm{reg}}^{(t)}(\cdot)$ denotes the regression head for the $t$-th task, and $\hat{y}_{i,\mathrm{reg}}^{(t)}$ denotes the  regression output for instance $i$.

\subsubsection{Token-Level Prediction Head}

The token-level prediction head $H_{\mathrm{tok}}^{(t)}(\cdot)$ is suitable for tasks that require predictions for each token or each local unit. For the $r$-th token $H_{i,r}$, the prediction result can be expressed as follows:
\begin{equation}
o_{i,r,\mathrm{tok}}^{(t)}=H_{\mathrm{tok}}^{(t)}(H_{i,r}), \qquad r=1,2,\ldots,N_i.
\end{equation}

\subsubsection{Spatial-Level Dense Prediction Head}

The spatial-level dense prediction head $H_{\mathrm{dense}}^{(t)}(\cdot)$ is suitable for tasks that require two-dimensional or three-dimensional spatial outputs, such as semantic segmentation maps, spatial heatmaps, regional state recognition, or spatial distribution reconstruction. Unlike token-level prediction heads, this type of output head further transforms the token-level representations obtained from the backbone network into spatially structured results. Its output can be expressed as follows:
\begin{equation}
    \hat{Y}_{i,\mathrm{dense}}^{(t)}
    =
    H_{\mathrm{dense}}^{(t)}
    \left(
    H_i; q_i^{(t)}
    \right),
\end{equation}
where $H_i$ denotes the token-level hidden representations output by the backbone network, $q_i^{(t)}$ denotes optional task prompts, query prompts, region prompts, or control conditions, and $H_{\mathrm{dense}}^{(t)}(\cdot)$ may internally include spatial reconstruction, query decoding, region mapping, or upsampling operations to generate the final dense prediction results.

\subsubsection{Sequence-Level Generative Head}

The sequence-level generative head $H_{\mathrm{gen}}^{(t)}(\cdot)$ is suitable for tasks that require the generation of sequences, control instructions, network policies, or multi-step reasoning results. Its autoregressive generation process can be expressed as follows:
\begin{equation}
    p\!\left(Y_i^{(t)} \mid T_i\right)
    =
    \prod_{r=1}^{R}
    \left[
    \mathrm{Softmax}
    \left(
    H_{\mathrm{gen}}^{(t)}
    \left(
    H_i, y_{i,<r}^{(t)}
    \right)
    \right)
    \right]_{y_{i,r}^{(t)}} .
\end{equation}
where $Y_i^{(t)}=\{y_{i,1}^{(t)},y_{i,2}^{(t)},\ldots,y_{i,R}^{(t)}\}$ denotes the target output sequence of instance $i$ for the $t$-th task, $y_{i,r}^{(t)}$ denotes the $r$-th output unit in the sequence, $y_{i,<r}^{(t)}$ denotes the generated historical outputs before the $r$-th position, $R$ denotes the output sequence length, and $[\cdot]_{y_{i,r}^{(t)}}$ denotes the probability corresponding to the target output unit $y_{i,r}^{(t)}$ in the generated probability distribution.

\subsection{Training Pipeline}

The training of WFMs follows a multi-stage pipeline consisting of general representation learning, task capability construction, and continual scenario adaptation. Specifically, the model first learns general cross-modal representations from large-scale wireless data through self-supervised pre-training. It is then adapted to specific downstream tasks through task fine-tuning. Finally, under continuously changing task requirements, scenario distributions, and network states, a dynamic environment alignment mechanism is introduced to improve cross-task transfer capability and cross-scenario generalization.

\subsubsection{Self-Supervised Pre-Training}

The self-supervised pre-training of WFMs mainly consists of two types of objectives: masked reconstruction and contrastive learning \cite{he2022masked}. For masked reconstruction, let the unified token stream be represented as follows:
\begin{equation}
T_i=\left\{t_{i,1},t_{i,2},\ldots,t_{i,N_i}\right\},
\end{equation}
where $t_{i,j}$ denotes the $j$-th token of the $i$-th instance, and $N_i$ denotes the number of tokens in this instance. Let $M_i$ denote the index set of masked tokens, and let $\tilde{T}_i$ denote the input sequence obtained by replacing the corresponding positions in $M_i$ with a special \texttt{[MASK]} token. Then, the masked token reconstruction loss can be formulated as
\begin{equation}
L_{\mathrm{mask}}
=
-\sum_i \sum_{j\in M_i}
\log p\!\left(t_{i,j}\mid \tilde{T}_i\right).
\end{equation}

For contrastive learning, let $T_{i,r}^{(a)}$ and $T_{i,r}^{(b)}$ denote the token representations at the $r$-th aligned position from the $a$-th and $b$-th data sources of the $i$-th instance, respectively. Based on this, the token-level cross-source contrastive loss can be expressed as follows:
\begin{equation}
L_{\mathrm{con}}
=
-\sum_i \sum_r
\log
\frac{
\exp\!\left(\mathrm{sim}(T_{i,r}^{(a)},T_{i,r}^{(b)})/\tau\right)
}{
\sum_j \exp\!\left(\mathrm{sim}(T_{i,r}^{(a)},T_{j,r}^{(b)})/\tau\right)
},
\end{equation}
where $\mathrm{sim}(\cdot,\cdot)$ denotes a similarity function, which is commonly implemented using cosine similarity, and $\tau$ denotes the temperature coefficient.

\subsubsection{Supervised Task Fine-Tuning}

The core role of task fine-tuning is to use task labels to adjust the output heads and part of the backbone parameters, thereby transforming the general cross-modal representations learned during pre-training into task-specific discriminative or predictive capabilities. Taking a classification task as an example, suppose that the $t$-th task contains $C_t$ classes, the ground-truth label of the $i$-th instance is $y_i^{(t)}$, and the probability predicted by the model that this instance belongs to class $c$ is $p_i^{(t)}(c)$. Then, the cross-entropy loss for task $t$ can be written as follows:
\begin{equation}
    L_{\mathrm{task}}
    =
    -\frac{1}{N_t}
    \sum_{i=1}^{N_t}
    \sum_{c=1}^{C_t}
    \mathbb{I}\!\left(y_i^{(t)}=c\right)
    \log p_i^{(t)}(c),
\end{equation}
where $N_t$ denotes the number of training instances for task $t$, and $\mathbb{I}(\cdot)$ denotes the indicator function, which equals $1$ if the condition inside the parentheses holds and $0$ otherwise. For regression, sequence generation, or dense prediction tasks, the above supervised loss can also be replaced with task-specific objectives such as mean squared error, negative log-likelihood, or structured prediction loss.

\subsubsection{Dynamic Environment Alignment}

Practical wireless networks are highly dynamic and scenario-dependent. Therefore, WFMs need to further incorporate a dynamic environment alignment mechanism. Unlike retraining the entire model from scratch, dynamic environment alignment emphasizes limited updates to task-related output heads and lightweight adaptation modules in the backbone network through parameter freezing, lightweight adaptation, and task inheritance, while keeping the shared backbone stable \cite{vandeven2024continual}. Accordingly, the loss function for dynamic environment alignment can be formulated as follows:
\begin{equation}
    L_{\mathrm{align}}
    =
    L_{\mathrm{task}}\left(\Theta;\mathcal{D}_{\mathrm{new}}\right)
    +
    \lambda_{\mathrm{reg}}
    \left\|
    \Theta-\Theta_{\mathrm{old}}^{*}
    \right\|_2^2 .
\end{equation}
where $\mathcal{D}_{\mathrm{new}}$ denotes the new data from the current task or current scenario, $L_{\mathrm{task}}\left(\Theta;\mathcal{D}_{\mathrm{new}}\right)$ denotes the task loss of the model on the new data, $\Theta_{\mathrm{old}}^{*}$ denotes the model parameters that have been adapted in the previous stage, and $\lambda_{\mathrm{reg}}$ controls the strength of parameter preservation. The second term, $\left\|\Theta-\Theta_{\mathrm{old}}^{*}\right\|_2^2$, is a parameter-preservation regularization term, which constrains the current model from deviating excessively from the previous model, thereby preserving existing knowledge as much as possible while adapting to the new environment.

\section{Case Study: An ISAC Foundation Model}

\begin{figure}[!t]
    \centering
    \includegraphics[width=\columnwidth]{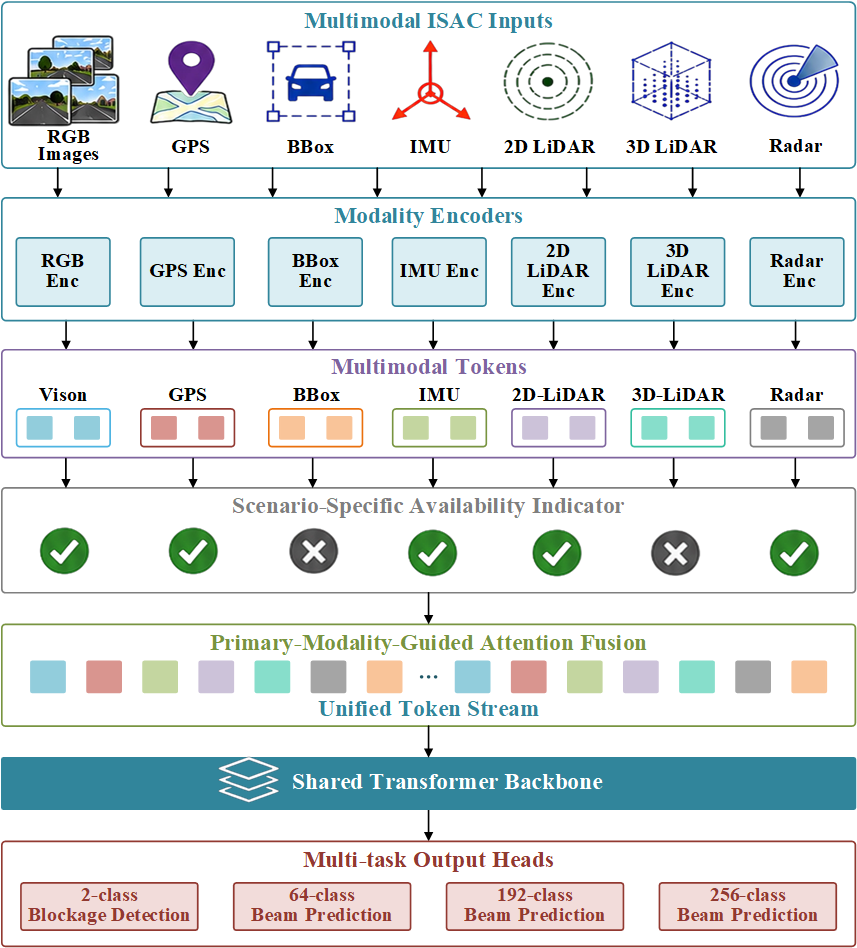}
    \caption{Architecture of the proposed ISAC foundation model.}
    \label{fig:isac_model_architecture}
\end{figure}

Based on the design principles of WFMs presented in Section III, we 
develop an ISAC foundation model as a representative case study with 
multimodal inputs and multi-task outputs. The model is built upon two datasets: the real-world DeepSense 6G dataset \cite{alkhateeb2023deepsense} and the simulation-based Multimodal-Wireless dataset \cite{mao2026mmw}. This 
instance integrates multi-source information, including visual 
observations, geometric locations, motion states, environmental sensing 
information, and wireless signals. It performs unified modeling for 
tasks such as beam prediction and blockage detection, aiming to validate 
the capability of the proposed framework in heterogeneous data 
representation, multi-task adaptation, and cross-scenario 
generalization. The architecture of the foundation model is illustrated 
in Fig.~\ref{fig:isac_model_architecture}.

\begin{figure}[!t]
    \centering
    \includegraphics[width=\columnwidth]{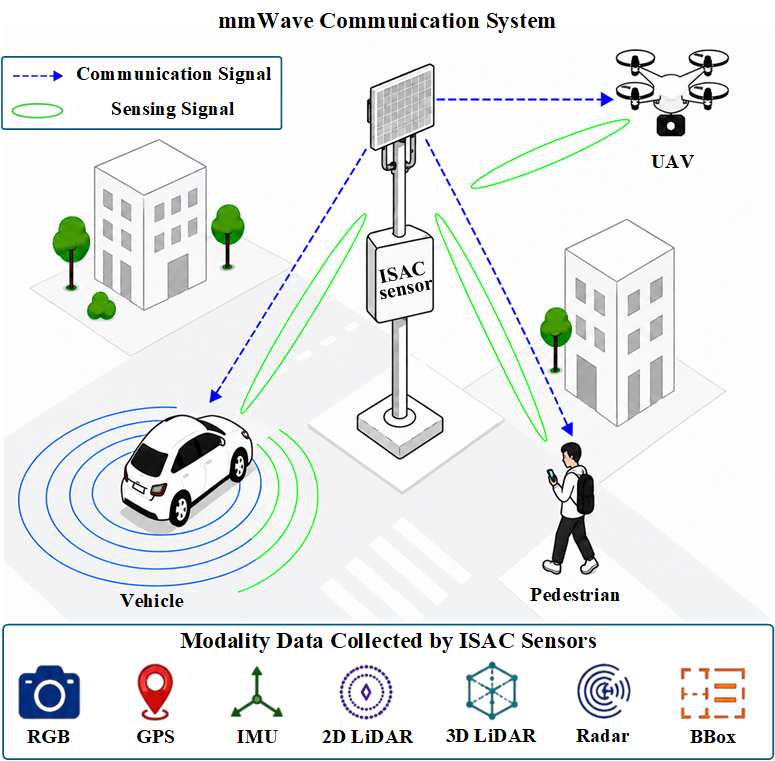}
    \caption{A typical ISAC scenario from the DeepSense 6G dataset.}
    \label{fig:isac_scenario}
\end{figure}

\subsection{ISAC Data Encoding and Fusion}

The constructed ISAC foundation model supports \textcolor{black}{seven} heterogeneous input modalities. Considering the differences among these modalities in terms of data structure, physical meaning, and sampling mechanism, we design modality-specific encoders as follows.

\subsubsection{RGB Modality}

The RGB modality mainly provides visual information such as environmental appearance, target semantics, and potential blockage relationships. It is an important sensing modality for supporting beam prediction and blockage detection in ISAC scenarios. During data processing, we first resize the raw images to a unified resolution and perform pixel normalization. Image augmentation is then applied to improve the robustness of the model against illumination variations and color perturbations. During encoding, RGB images are fed into a pre-trained ViT-based vision encoder to extract high-level visual features.

\subsubsection{GPS Modality}

The GPS modality is mainly used to characterize the relative spatial relationship between the base station and the user terminal, providing stable geometric priors for beam selection, link quality assessment, and blockage detection. During data processing, we do not directly use raw longitude--latitude values or absolute coordinates. Instead, we compute the two-dimensional displacement, relative distance, and azimuth angle of the terminal with respect to the base station, and employ sine or cosine representations to avoid discontinuities caused by angular periodic boundaries. During encoding, the GPS vector is fed into an MLP encoder to extract spatial location features, which are further mapped to a unified dimension through a linear layer to form token-level geometric relationship representations.

\subsubsection{IMU Modality}

The IMU modality is mainly used to supplement the motion state and attitude information of the user terminal, providing motion-state priors for link variation prediction and beam switching decisions in dynamic scenarios. During data processing, information such as altitude, distance, attitude angles, and three-axis acceleration is organized into fixed-length structured vectors and then normalized. Missing fields are filled with zero values. During encoding, the IMU vector is fed into an MLP encoder to extract motion-state features, which are further mapped to a unified dimension. 

\subsubsection{BBox Modality}

The BBox modality is mainly derived from object detection results and is used to describe object-level semantic structures in the scene, providing explicit object priors for the model to identify key objects such as vehicles, pedestrians, and potential blockers. During data processing, we extract structured information for each detected object, including its category, bounding-box center coordinates, width, height, and area, and construct fixed-length object-structure vectors through truncation or zero padding. During encoding, the BBox vector is fed into an MLP encoder to extract object-level semantic structure features, which are further mapped to a unified dimension through a linear layer to form token-level object representations.

\subsubsection{2D LiDAR Modality}

The 2D LiDAR modality is mainly used to provide distance scanning information in the planar space, which can reflect the geometric contours of the surrounding environment and the distribution of obstacles, thereby offering stable planar geometric sensing priors for the model. During data processing, we first read the raw scanning matrix or range-angle sequence, flatten it into a one-dimensional scanning vector, and unify the input length through truncation or zero padding. During encoding, the 2D LiDAR vector is fed into an MLP encoder to extract planar distance distribution features, which are further mapped to a unified dimension through a linear layer to form token-level planar sensing representations.

\subsubsection{3D LiDAR Modality}

The 3D LiDAR modality is mainly used to provide three-dimensional spatial structure information of the environment. It can characterize the geometric relationships of targets and obstacles in terms of height, depth, and spatial distribution, thereby providing three-dimensional sensing priors for complex ISAC scenarios. During data processing, we first read the three-dimensional coordinates from the point cloud and remove invalid values. The irregular point cloud is then projected onto a bird's-eye view (BEV) plane, thereby converting point-cloud data with a variable number of points into a regular two-dimensional structure. During encoding, the BEV occupancy map is fed into a map-style convolutional encoder to extract three-dimensional spatial structure features, which are further mapped to a unified dimension through a linear layer to form token-level three-dimensional spatial representations.

\subsubsection{Radar Modality}

The Radar modality is mainly used to provide electromagnetic echo intensity, range, angle, and Doppler-related information. It can complement the limitations of visual and geometric modalities under illumination variations and partial blockage conditions, thereby providing radar sensing priors for communication-state assessment in complex environments. During data processing, we first take the magnitude of the complex Radar data to preserve echo intensity information. For multi-channel or multi-slice data, mean or max aggregation is applied to obtain a two-dimensional response map. Logarithmic compression, size normalization, and standardization are then performed. During encoding, the Radar response map is fed into a map-style convolutional encoder to extract local echo patterns and spatial response structures, which are further mapped to a unified dimension through a linear layer to form token-level radar sensing representations.

\subsection{Primary-Modality-Guided Attention Fusion}

After obtaining the token-level outputs from the modality-specific encoders, we first set RGB as the primary modality because it contains rich scene semantics, spatial structures, and blockage relationships, and use it as the semantic reference for cross-modal fusion. Subsequently, we design a primary-modality-guided attention fusion mechanism to organize the tokens of auxiliary modalities into a shared representation space with RGB as the reference.

Since the available modalities of instances may vary across different ISAC scenarios, we first assign an availability indicator to each modality. Let $\bar{z}_i^{(k)}$ denote the projected representation of the $k$-th modality in the $i$-th instance, and let $m_i^{(k)}\in\{0,1\}$ denote its scenario-specific availability indicator, where $m_i^{(k)}=1$ indicates that the modality is available and $m_i^{(k)}=0$ indicates that the modality is missing in this scenario. Denote the projected representation of the RGB primary modality as $\bar{z}_i^{(v)}$. Then, the primary-modality-guided attention fusion representation can be written as follows:
\begin{equation}
    T_i^{\mathrm{align}}
    =
    \mathrm{Attention}
    \left(
    \bar{z}_i^{(v)} W_Q,
    \bar{Z}_i W_K,
    \bar{Z}_i W_V;
    m_i
    \right),
\end{equation}
where $W_Q$, $W_K$, and $W_V$ denote the query, key, and value projection matrices, respectively; $\bar{Z}_i=[\bar{z}_i^{(1)};\bar{z}_i^{(2)};\cdots;\bar{z}_i^{(K)}]$ denotes the cross-modal context composed of the representations of all modalities; and $m_i=\{m_i^{(1)},m_i^{(2)},\ldots,m_i^{(K)}\}$ denotes the modality availability mask of the current instance. Furthermore, the masked attention operation can be expressed as follows:
\begin{equation}
    \mathrm{Attention}(Q,K,V;m_i)
    =
    \mathrm{Softmax}
    \left(
    \frac{QK^{T}}{\sqrt{d}}
    +
    \Gamma_i
    \right)V,
\end{equation}
where $d$ denotes the feature dimension, and $\Gamma_i$ denotes the mask term generated according to modality availability. When the $k$-th modality is available, $\Gamma_i^{(k)}=0$; when this modality is missing, $\Gamma_i^{(k)}=-\infty$, so that it receives an approximately zero weight after attention normalization.

\subsection{Shared Transformer Backbone and Task-Specific Heads}

After primary-modality-guided attention fusion, the multimodal tokens are fed into a shared backbone network to further model high-level correlations among different modalities, scenarios, and tasks. The backbone network consists of multiple Transformer Encoder layers, which employ the self-attention mechanism to perform contextual modeling over the aligned token sequence, thereby learning transferable shared wireless representations. Unlike training independent models for individual tasks, the shared backbone network can reuse representation capabilities across different tasks and provide a unified feature basis for subsequent multi-task prediction.

Based on the different scenario settings in the DeepSense 6G 
and Multimodal-Wireless datasets, we further design two representative ISAC tasks, namely beam prediction and blockage detection. Since different tasks vary in label space, discrimination granularity, and semantic objectives, task-specific output heads are assigned to different task groups after the shared backbone network. In this way, parameter sharing can be maintained in the underlying modality encoding, representation fusion, and backbone network, while independent task heads can adapt to the output requirements of different tasks.

\subsubsection{Multi-Granularity Beam Prediction}

\begingroup
\color{black}

The beam prediction task aims to predict the optimal beam index from 
current communication and sensing observations under different codebook 
settings. The proposed framework is evaluated on both the DeepSense 6G 
and Multimodal-Wireless datasets, which provide multimodal sensing and 
wireless communication information for beam prediction. Different 
codebook granularities are considered within the unified framework. 

The available input modalities vary across scenarios. Basic scenarios 
mainly include RGB and GPS, while extended scenarios may additionally 
include \textcolor{black}{IMU, BBox, 2D/3D LiDAR, and Radar} 
\cite{demirhan2022radar}. Missing modalities are handled using 
availability masks, and the available modalities are fused to obtain a 
unified task representation $h_i$.

For the beam prediction task, we assign an independent $C$-class 
classification head. Its output can be written as follows:
\begin{equation}
    o_i^{C}=H_{C}(h_i),
\end{equation}
where $H_C(\cdot)$ denotes the $C$-class beam prediction head.
\endgroup

\subsubsection{Link Blockage Detection}

\begingroup
\color{black}

The link blockage detection task aims to determine whether the current 
communication link is affected by blockage caused by vehicles, 
pedestrians, or other obstacles. It is formulated as a binary 
classification task and complements beam prediction by focusing on link 
availability and the line-of-sight relationship between the transmitter 
and receiver \textcolor{black}{\cite{charan2021vision}}.

\endgroup

The blockage detection task uses the available environmental sensing 
modalities, including RGB images and other scene-related information. 
These modalities are processed by their corresponding encoders and 
fused to obtain the task representation $h_i$ through the shared 
multimodal backbone.

For the blockage detection task, we assign an independent binary classification head. Its output can be written as follows:
\begin{equation}
    o_i^{2}=H_{2}(h_i),
\end{equation}
where $H_{2}(\cdot)$ denotes the 2-class blockage detection head.

\subsection{ISAC-Oriented Stage-Wise Training Pipeline}

\begin{figure*}[!t]
    \centering
    \includegraphics[width=0.83\textwidth]{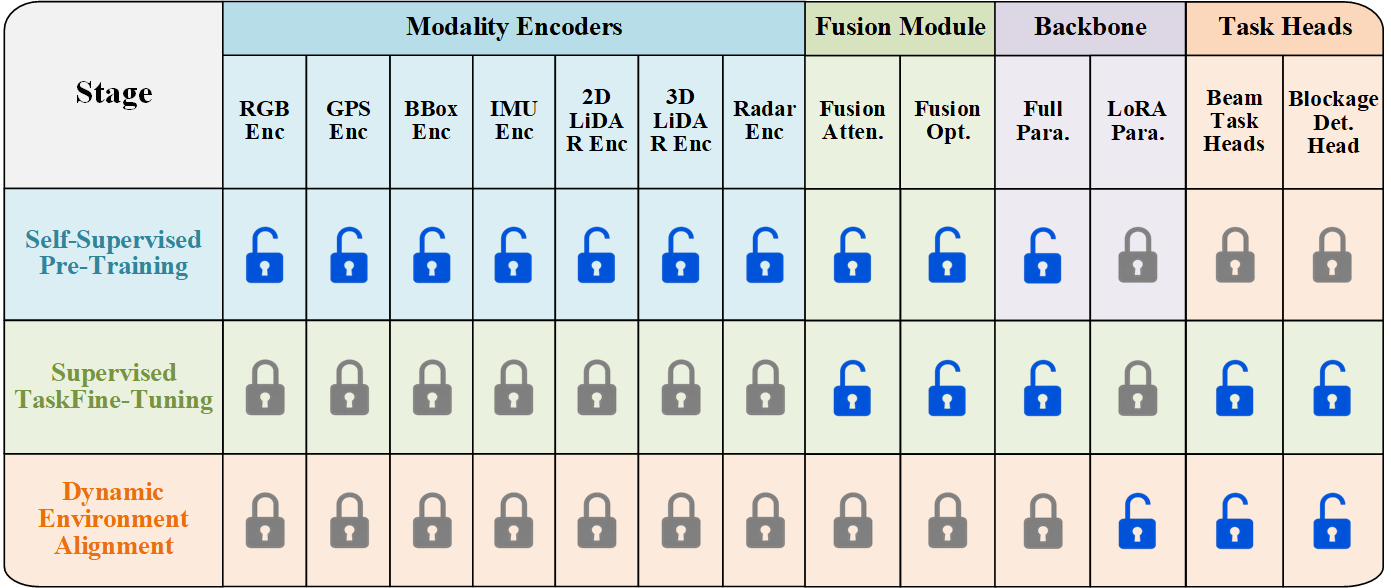}
    \caption{The stage-wise training procedure and parameter freezing strategy.}
    \label{fig:stagewise_training_summary}
\end{figure*}

In the ISAC foundation model, we adopt a stage-wise training procedure consisting of pre-training, task fine-tuning, and dynamic environment alignment, as illustrated in Fig.~\ref{fig:stagewise_training_summary}. Specifically, pre-training is first performed to learn transferable general ISAC data representations. Task fine-tuning is then conducted to adapt the model to different ISAC tasks. Finally, dynamic environment alignment is introduced to improve the continual adaptability of the model under variations in ISAC scenarios and tasks.

\subsubsection{Self-Supervised Pre-Training}

In the pre-training stage, the model primarily learns general cross-modal representation relationships among multi-source heterogeneous modalities. For the masked reconstruction objective, the training focuses on the modality encoders, the shared backbone network, and the auxiliary reconstruction head, enabling the model to recover masked tokens based on contextual information and thereby learn local structures and contextual dependencies in ISAC data. For the cross-modal contrastive learning objective, the training further involves the multimodal fusion module, encouraging different modalities to establish more consistent semantic and statistical correspondences in the shared representation space. In this stage, task-specific output heads are excluded from the optimization process, since the objective is not to adapt the model to a specific task, but to learn transferable ISAC representations.

\subsubsection{Supervised Task Fine-Tuning}

After self-supervised pre-training, the model is adapted to specific ISAC tasks through task fine-tuning, including multi-granularity beam prediction and link blockage detection. The core objective of this stage is to transform the general wireless representations learned during pre-training into task-specific discriminative capabilities. Therefore, task fine-tuning typically updates the task-specific output heads and the shared backbone network, while the multimodal fusion module may be slightly updated when necessary. In contrast, the parameters of the multimodal fusion module are usually kept frozen or updated with a smaller learning rate to avoid disrupting the general modality representations learned during pre-training.

\subsubsection{Dynamic Environment Alignment}

After task fine-tuning, the model has acquired basic task capabilities. However, in practical ISAC networks, scenario distributions, channel conditions, user locations, device states, service loads, and available modality combinations may continuously change. Therefore, we further introduce a dynamic environment alignment stage, allowing the model to adapt to new tasks or scenarios based on inherited parameters. Unlike task fine-tuning, dynamic environment alignment does not aim to relearn the task itself, but instead focuses on limited parameter calibration based on existing task capabilities. In this way, the model can improve its adaptability to new environments while preserving previously acquired knowledge as much as possible. Specifically, this stage employs parameter-efficient fine-tuning techniques to perform limited calibration of the task output heads and the backbone network, thereby balancing environmental adaptation and knowledge preservation.

During dynamic environment alignment, we control the range of trainable parameters through parameter freezing and local update strategies. According to the update degree of the backbone network, three representative adaptation strategies can be adopted. First, task-head adaptation updates only the output head of the current task, while keeping the modality encoders, fusion module, and shared backbone network frozen. This strategy is suitable for scenarios with minor task differences, limited sample sizes, or requirements for rapid output adaptation. Second, parameter-efficient backbone adaptation updates the task output head and introduces parameter-efficient fine-tuning modules such as LoRA to lightly adapt the shared backbone network, thereby enhancing the model's adaptability to new tasks or scenarios at a relatively low training cost. Third, full backbone adaptation updates the task output head while fully fine-tuning the shared backbone network, enabling stronger representation adjustment capability. This strategy is suitable for scenarios with substantial task differences or significant distribution shifts, but it incurs higher training costs and is more likely to perturb previously acquired knowledge.

\section{Experiments and Analysis}

\subsection{Experimental Settings}

To validate the effectiveness of the proposed ISAC foundation model, we construct a data engine using \textcolor{black}{the DeepSense 6G\cite{alkhateeb2023deepsense} and Multimodal-Wireless datasets\cite{mao2026mmw}}, and conduct experiments on two types of tasks: beam prediction and blockage detection. 

\textcolor{black}{
The two datasets are processed and evaluated separately according to 
their respective data-splitting protocols. The DeepSense 6G experiments 
cover 39 scenarios, including 21 scenarios for 64-class beam prediction, 
13 scenarios for binary blockage detection, four scenarios for 256-class 
beam prediction, and one scenario for 192-class beam prediction. The 
Multimodal-Wireless experiment is conducted on three scenes, namely 
Town03\_Tjunction, Town05\_ringroad, and Town10\_curvyroad, and is 
formulated as a single-frame 64-class beam prediction task.
}

The multimodal inputs include RGB, GPS, IMU, BBox, 2D LiDAR, 3D LiDAR, and Radar modalities. The metadata includes scenario ID, sample index, collection conditions, signal configuration, and modality source. The modality availability indicator is used to distinguish available and missing modalities in each instance. 
The task labels are mapped to beam classes or blockage-state classes according to different scenarios. \textcolor{black}{For the Multimodal-Wireless dataset, the 64 candidate beams and their corresponding labels are generated according to the 64-point DFT codebook and beamforming-gain-based beam selection method described in the official dataset paper \cite{mao2026mmw}.} Through this unified data interface, different scenarios and modality combinations can be organized within the same training framework for the foundation model.

For model configuration, modality-specific encoders are designed according to the data structures of different modalities, and all modalities are mapped into 128-dimensional tokens. For the RGB modality, we adopt DINOv2 ViT-B/14 as the visual backbone network \cite{oquab2023dinov2}. GPS, BBox, IMU, and 2D LiDAR are encoded using two-layer MLP encoders. Both 3D LiDAR and Radar are encoded using map-style convolutional encoders, each consisting of three convolutional and nonlinear mapping blocks. The shared backbone network consists of 4 Transformer Encoder layers, with the number of attention heads set to four. For task outputs, independent heads are configured for 2-class blockage detection and 64-, 192-, and 256-class beam prediction. 
AdamW is used as the optimizer with a weight decay of $1\times10^{-4}$. 
The learning rate is set to $1\times10^{-4}$ for the DeepSense 6G 
experiments and $3\times10^{-5}$ for the Multimodal-Wireless experiment.

The experimental implementation is based on Python 3.12.12 and PyTorch 2.11.0, with CUDA 12.4 used for GPU acceleration. All training and inference experiments are conducted on an NVIDIA A800 80GB GPU.

\subsection{Multi-Scenario Comparative Experiment}

To evaluate the proposed ISAC foundation model, we conduct scene-level comparisons on the DeepSense 6G and Multimodal-Wireless datasets. First, we select Scenes 9, 13, 23, 31, and 33 from DeepSense 6G.
We adopt Top-3 Accuracy as the evaluation metric and compare our method 
with several single-modality methods. The Top-3 Accuracy comparison 
between single-modality methods and the proposed multimodal method across 
different scenarios is summarized in Table~\ref{tab:beam64_scene_compare}.

\begin{table}[!t]
\centering
\caption{\textcolor{black}{Accuracy comparison of single-modality and multimodal methods across DeepSense 6G scenes.}}
\label{tab:beam64_scene_compare}

\small
\setlength{\tabcolsep}{3.2pt}
\renewcommand{\arraystretch}{1.15}

\begin{tabular}{c c c c c c}
\hline
Method & Scene 9 & Scene 13 & Scene 23 & Scene 31 & Scene 33 \\
\hline
GPS      & 17.10 & 21.95 & 69.30 & 41.86 & 42.11 \\
RGB      & 88.67 & 52.85 & 81.27 & 77.01 & 64.60 \\
BBox     & --    & 28.46 & --    & --    & --    \\
IMU      & --    & --    & 46.56 & --    & --    \\
2D LiDAR & 80.61 & --    & --    & --    & --    \\
3D LiDAR & --    & --    & --    & 21.17 & 29.03 \\
Radar    & 39.43 & --    & --    & 18.68 & 27.85 \\
Ours     & \textbf{91.07} & \textbf{64.23} & \textbf{89.03} & \textbf{82.47} & \textbf{75.67} \\
\hline
\end{tabular}
\end{table}

As shown in Table~\ref{tab:beam64_scene_compare}, different 
modality-based methods exhibit clear performance differences across 
representative scenarios. As the primary modality, RGB can provide rich 
scene semantics, spatial structures, and environmental contexts, and 
therefore achieves favorable prediction results in most scenarios. 
However, single-modality methods based on GPS, IMU, Radar, and LiDAR show 
considerable performance fluctuations across different scenarios, 
indicating that a single modality usually captures only partial 
attributes of the communication environment and is insufficient to 
stably support fine-grained beam prediction in complex scenarios. In 
contrast, the proposed method achieves the highest Top-3 Accuracy in all 
scenarios, demonstrating that the multimodal token encoding and fusion 
mechanism can more effectively integrate heterogeneous modality 
information, thereby improving the cross-scenario adaptability and beam 
prediction performance.

\begin{figure}[!t]
	\centering
	\includegraphics[width=\columnwidth]{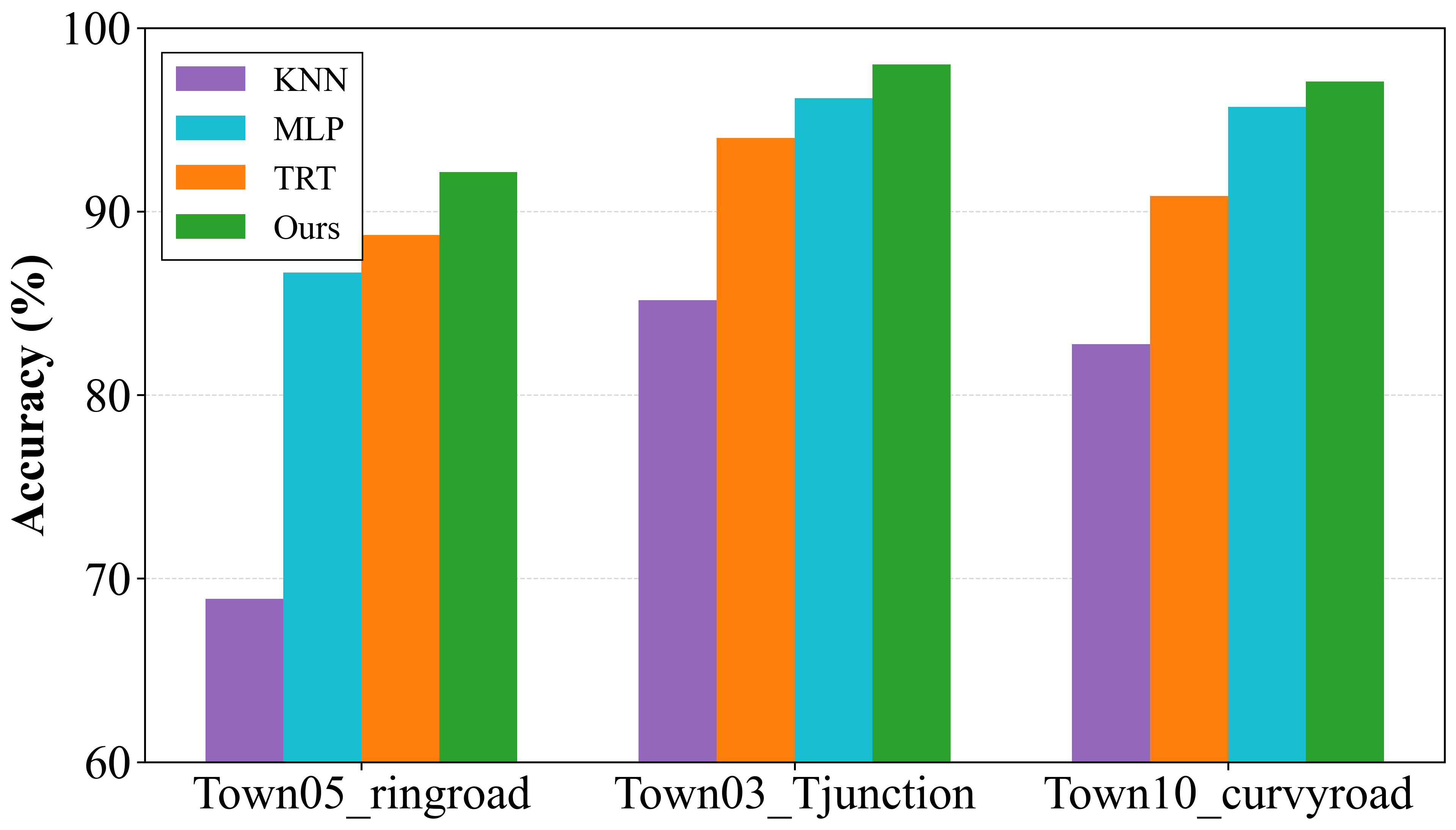}
	\caption{\textcolor{black}{Accuracy comparison of KNN, MLP, TRT, and Ours on three Multimodal-Wireless scenes.}}
	\label{fig:mmw_three_scene_compare}
\end{figure}

\begingroup
\color{black}

In addition, a scene-level comparative experiment is conducted on the 
Multimodal-Wireless dataset to further evaluate the 
single-frame beam prediction performance of different models. The 
experiment uses three scenes, namely Town03\_Tjunction, 
Town05\_ringroad, and Town10\_curvyroad. KNN, MLP, Token-Routing-based Multimodal Transformer 
(TRT) \cite{kim2026transformer}, and the proposed 
method are evaluated under the same 64-class beam prediction setting 
with the same RGB, GPS, and 3D LiDAR inputs. Fig.~\ref{fig:mmw_three_scene_compare} 
presents the Top-3 accuracy comparison among the four methods across the 
three scenes.

\endgroup

\begingroup
\color{black}

As shown in Fig.~\ref{fig:mmw_three_scene_compare}, the proposed method 
achieves the highest accuracy across all three Multimodal-Wireless 
scenes. Together with the DeepSense 6G results in 
Table~\ref{tab:beam64_scene_compare}, these results demonstrate that the 
proposed multimodal architecture can effectively integrate heterogeneous 
modalities and maintain strong beam prediction performance across 
different datasets and scene conditions.

\endgroup

\subsection{Multimodal Comparative Experiment}

\begin{figure}[!t]
    \centering
    \includegraphics[width=\columnwidth]{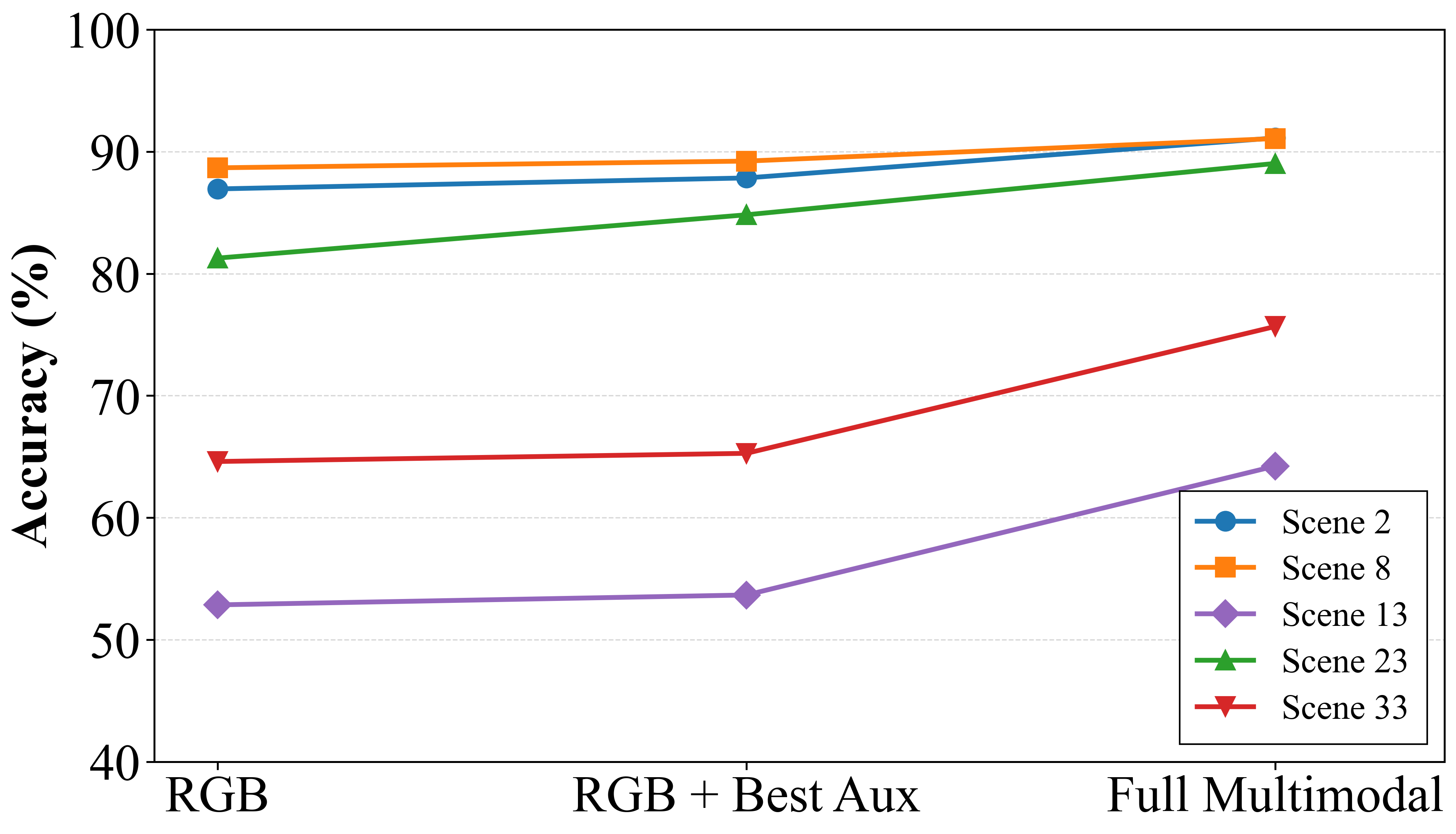}
    \caption{Accuracy variation after introducing auxiliary modalities on the DeepSense 6G dataset.}
    \label{fig:increasing_top3_scenes}
\end{figure}

To evaluate the contributions of different modalities and the effectiveness of multimodal fusion, we conduct two experiments on the DeepSense 6G dataset. First, We compare the classification accuracy under three input configurations: 
RGB, RGB + Best Aux, and Full Multimodal. Here, RGB denotes the use of 
only the visual modality; RGB + Best Aux denotes the addition of the 
best-performing auxiliary modality in the current scenario on top of RGB; 
and Full Multimodal denotes the use of all available multimodal information 
in the corresponding scenario. Fig.~\ref{fig:increasing_top3_scenes} 
presents the accuracy results of modality-incremental configurations across 
different scenarios.

As shown in Fig.~\ref{fig:increasing_top3_scenes}, the model accuracy 
generally improves as auxiliary modalities are gradually introduced. This 
indicates that, in addition to the RGB visual modality, other auxiliary 
modalities can provide extra geometric relationships, motion states, 
environmental structures, and link-related information, thereby further 
enhancing the beam prediction capability of the model. In particular, for 
complex scenarios where RGB representations are relatively insufficient, 
the performance gains brought by auxiliary modalities are more pronounced. 
Meanwhile, even in scenarios where RGB already achieves strong prediction 
results, auxiliary modalities can still provide complementary information, 
demonstrating that multimodal information offers stable complementary gains 
in real-world scenarios.

\begin{figure}[!t]
	\centering
	\includegraphics[width=\columnwidth]{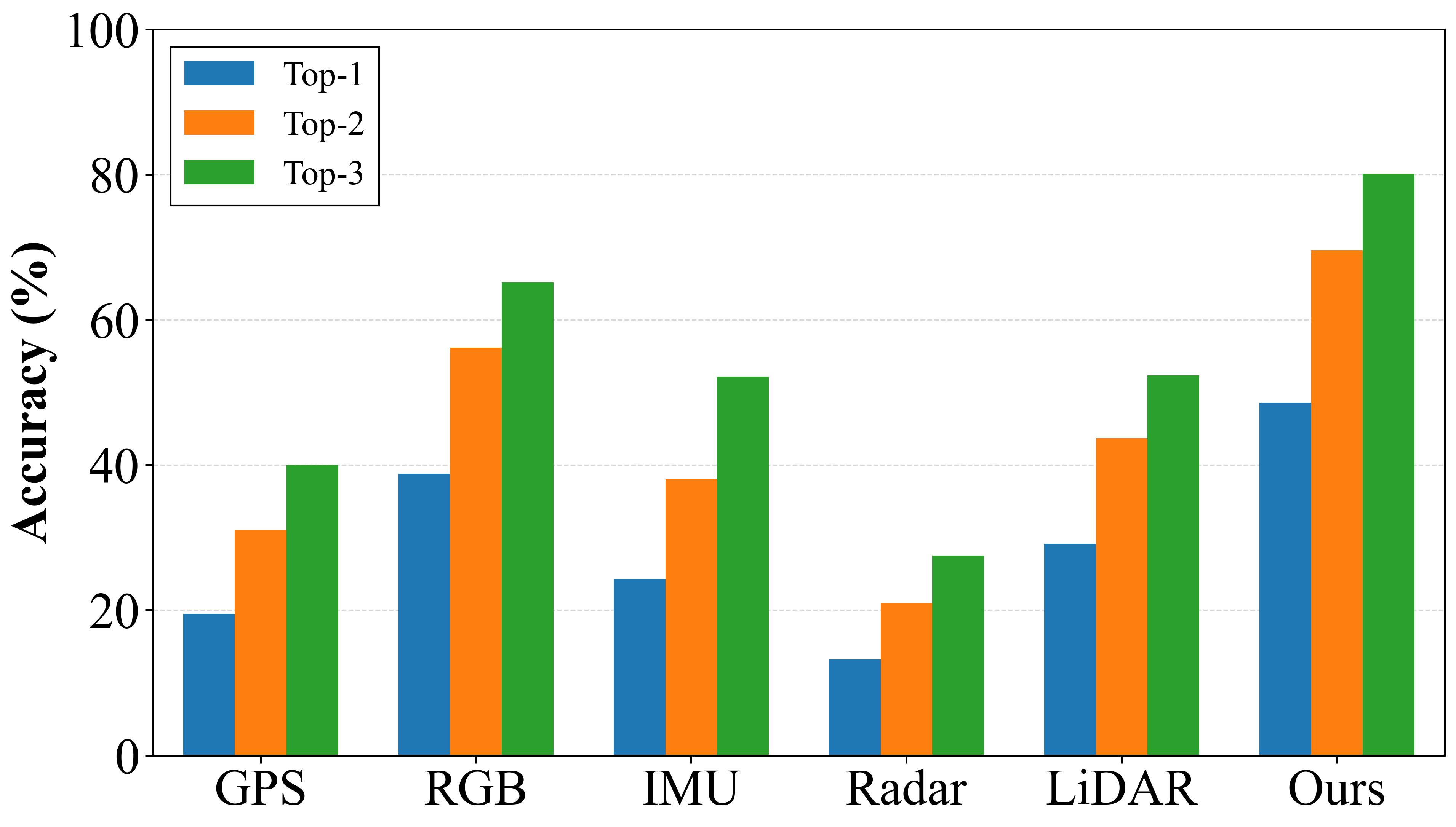}
	\caption{\textcolor{black}{Accuracy comparison between single-modality methods and multimodal fusion methods on the DeepSense 6G dataset.}}
	\label{fig:beam64_overall_average}
\end{figure}

\textcolor{black}{Second,} we design a comparative experiment between 
single-modality and multimodal methods, comparing the proposed method 
with single-modality methods including GPS, RGB, IMU, Radar, and LiDAR, 
as well as the multimodal Fusion method. Here, Fusion denotes a classification model 
based on the direct concatenation of multimodal features. The experimental 
results are shown in Fig.~\ref{fig:beam64_overall_average}.

As shown in Fig.~\ref{fig:beam64_overall_average}, different 
single-modality methods exhibit clear differences in accuracy, indicating 
that different modalities contribute differently to the beam prediction 
task. Among them, the RGB modality achieves the best performance among all 
single-modality methods. LiDAR and IMU outperform GPS and Radar, but their 
performance remains significantly lower than that of RGB, suggesting that 
geometric structure and motion-state information provide useful auxiliary 
value but are still insufficient to stably support fine-grained beam 
prediction when used alone. Compared with single-modality methods, the 
Fusion method achieves higher prediction accuracy by directly concatenating 
multimodal features, indicating the existence of complementary relationships 
among multimodal information. In comparison, the proposed method achieves 
the best prediction performance, demonstrating that it can not only exploit 
scene semantics from the visual modality, but also further incorporate 
auxiliary information such as geometric location, motion state, and 
environmental structure, thereby improving the overall accuracy of beam 
prediction.

\subsection{Multi-Task Comparative Experiment}
	
\begin{figure}[!t]
	\centering
	\includegraphics[width=\columnwidth]{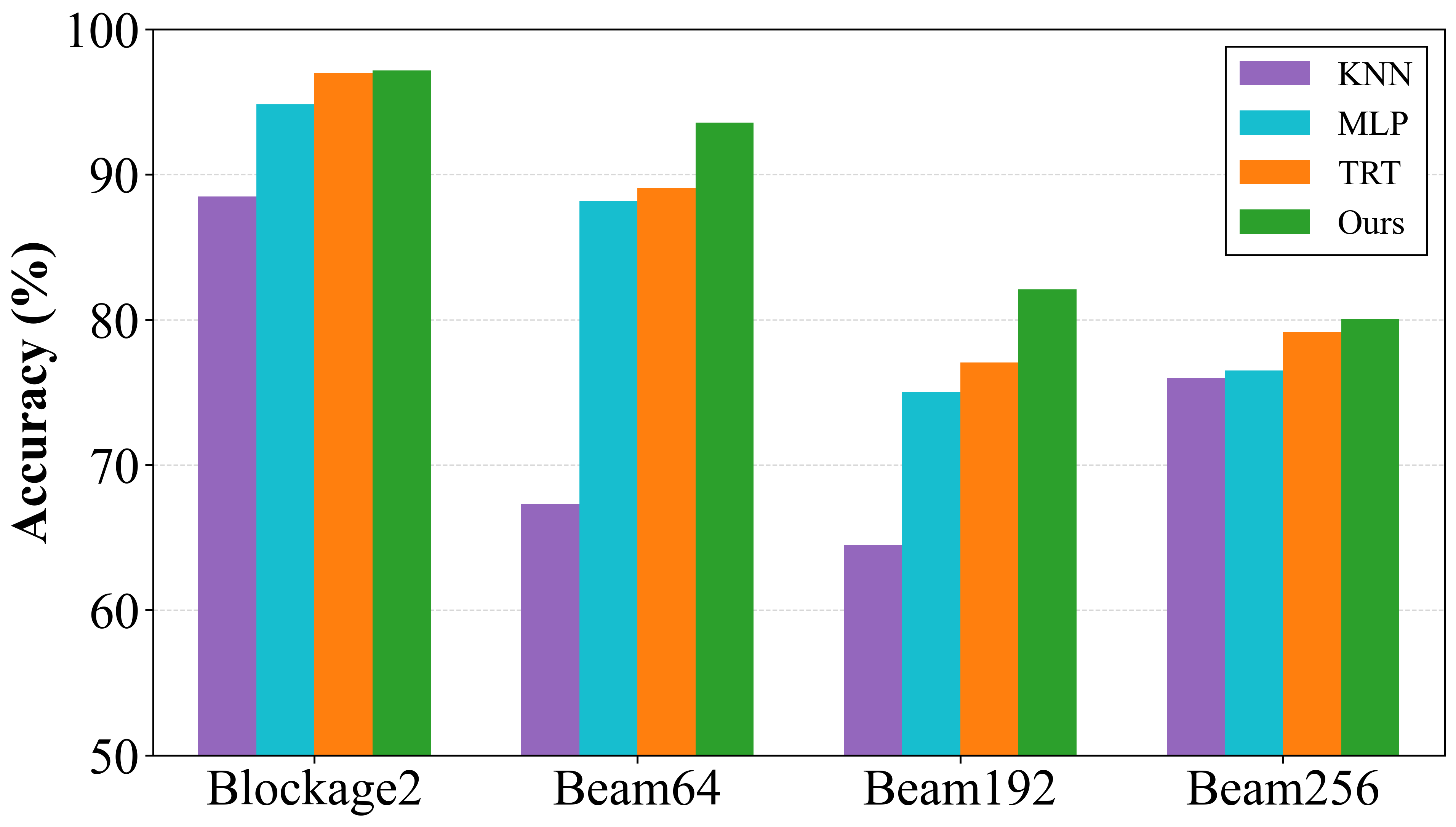}
	\caption{\textcolor{black}{Accuracy comparison among KNN, MLP, TRT, and the proposed method across different DeepSense 6G classification tasks.}}
	\label{fig:classification_task_compare}
\end{figure}

To further evaluate the performance of the proposed method on different 
classification tasks, we conduct this experiment 
\textcolor{black}{on the DeepSense 6G dataset 
}. KNN, MLP, and 
\textcolor{black}{TRT} are introduced as baseline models. 
Fig.~\ref{fig:classification_task_compare} compares the performance of 
different methods on four classification tasks, including 2-class 
blockage detection (Blockage2), 64-class beam prediction (Beam64), 
192-class beam prediction (Beam192), and 256-class beam prediction 
(Beam256).

\begingroup
\color{black}

As shown in Fig.~\ref{fig:classification_task_compare}, the proposed 
method achieves the best performance among all compared models across 
the four evaluated DeepSense 6G tasks. This result demonstrates that the 
proposed multimodal framework can effectively support different task 
types and classification granularities within a unified modeling 
architecture.

\endgroup

\subsection{Comparative Experiments on Training Strategies}

During dynamic environment alignment, \textcolor{black}{we conduct the 
experiment on the DeepSense 6G dataset 
under the Beam64 task.} The model needs to balance adaptation to new 
scenarios with preservation of previously acquired knowledge. To verify 
the impact of different parameter update strategies on task performance, 
we compare three representative adaptation strategies: Task-Head 
Adaptation (Task-Head Adapt.), Parameter-Efficient Backbone Adaptation 
(LoRA Adapt.), and Full Backbone Adaptation (Full Adapt.).

\begin{figure}[!t]
	\centering
	\includegraphics[width=\columnwidth]{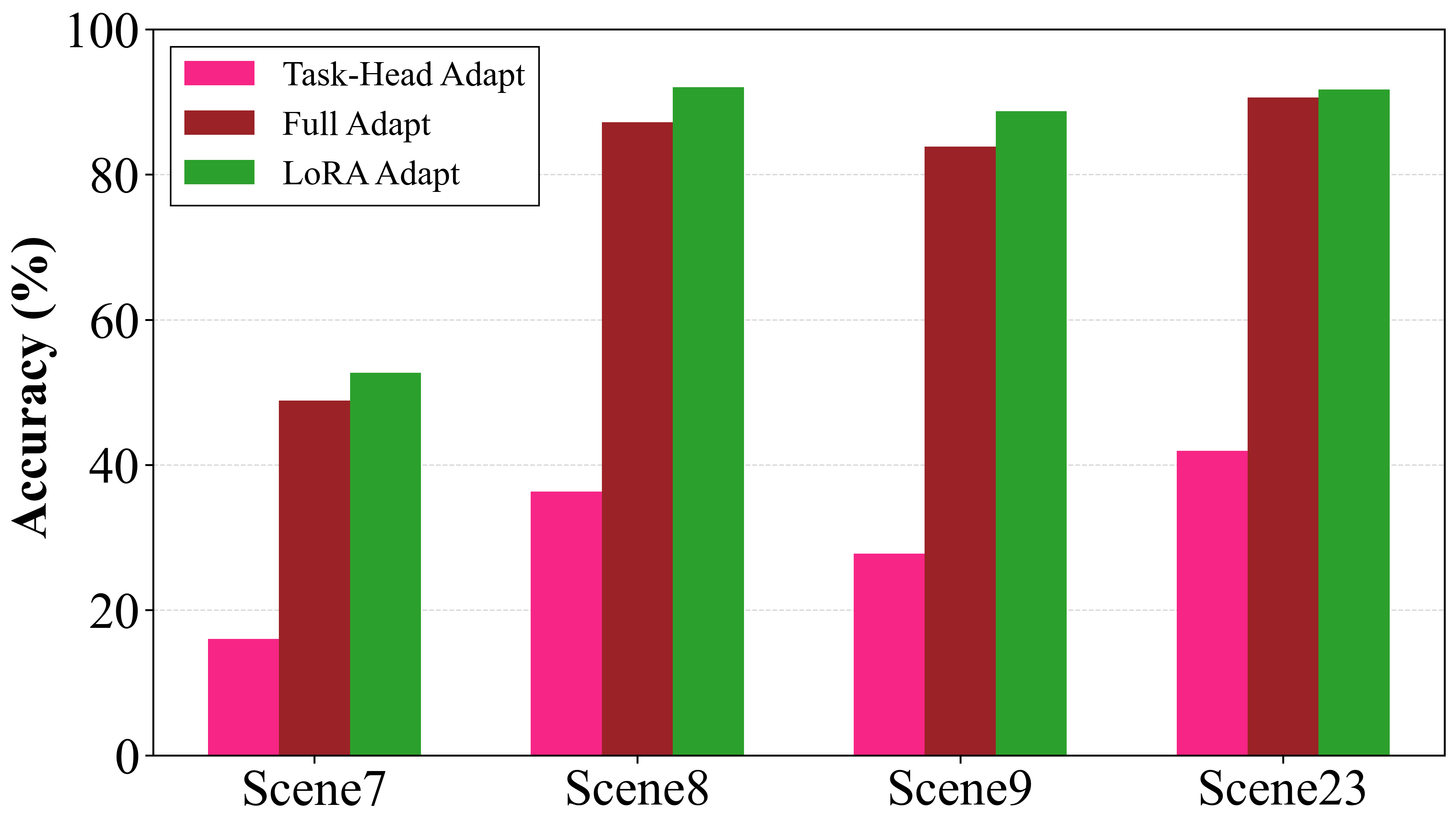}
	\caption{\textcolor{black}{Accuracy comparison of different parameter update strategies during dynamic environment alignment on the DeepSense 6G dataset.}}
	\label{fig:freezing_strategy_beam64}
\end{figure}

As shown in Fig.~\ref{fig:freezing_strategy_beam64}, different parameter update strategies have a significant impact on the alignment performance of the model in dynamic environments. Task-Head Adapt. shows relatively weak overall performance, indicating that updating only the task output head is insufficient to fully adapt to multimodal distribution shifts and complex beam discrimination boundaries in dynamic scenarios. In contrast, Full Adapt. improves task adaptation by expanding the range of trainable parameters. However, full-parameter updating may also disturb the ISAC knowledge learned previously, thereby affecting the stable preservation of existing knowledge. LoRA Adapt. achieves the best performance among the three strategies, demonstrating that parameter-efficient backbone adaptation can effectively calibrate task-relevant high-level features while maintaining the stability of previously acquired knowledge.

\subsection{Overall Performance Comparison}

\begin{figure}[!t]
    \centering
    \includegraphics[width=\columnwidth]{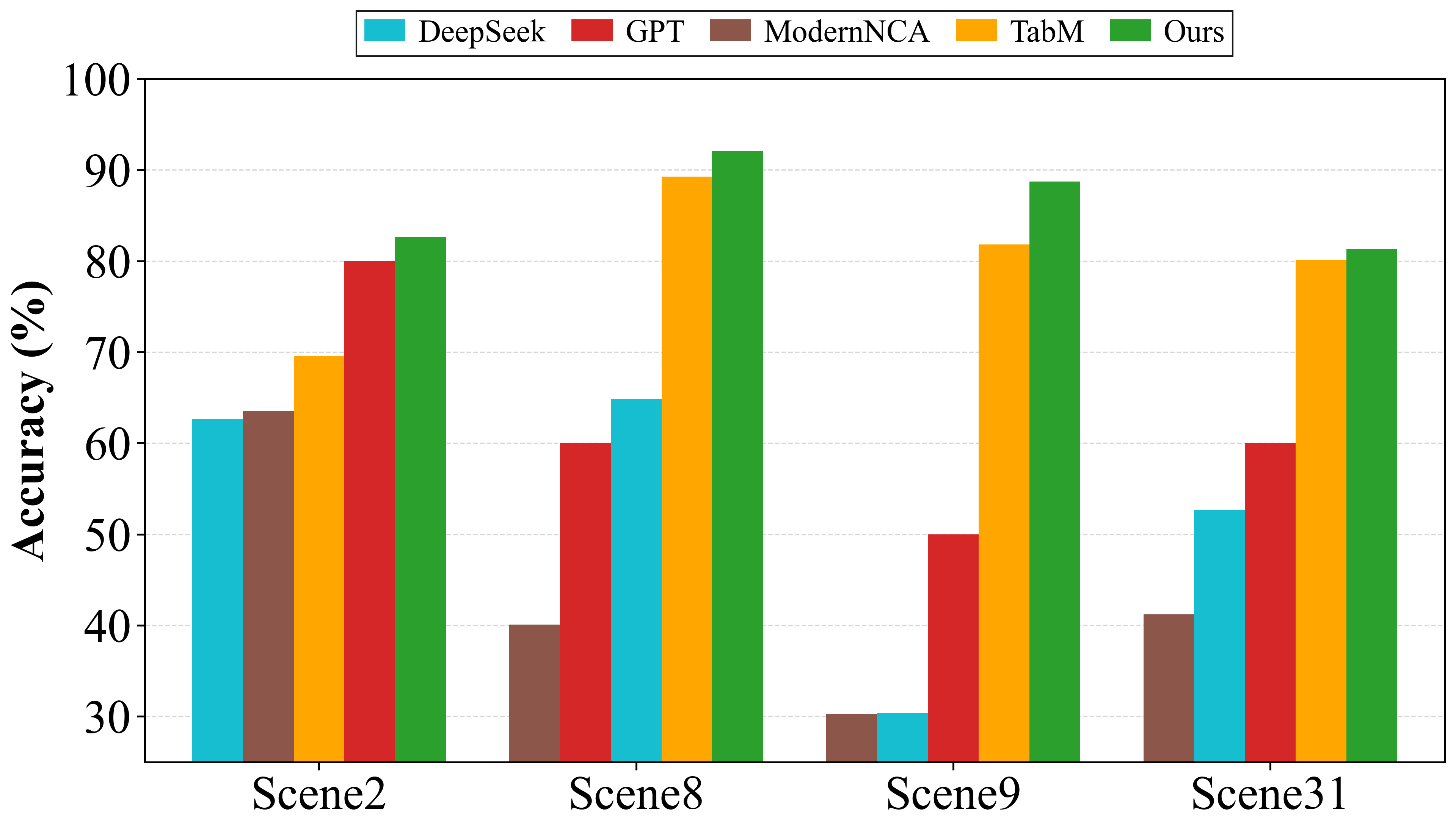}
    \caption{\textcolor{black}{Performance comparison of different prediction models across representative DeepSense 6G scenarios.}}
    \label{fig:token_baseline_top3}
\end{figure}

To further validate the overall performance of the proposed method, we conduct this experiment on the DeepSense 6G dataset and introduce two lightweight models, ModernNCA \cite{ye2024modernnca} and TabM \cite{gorishniy2024tabm}, and two Large Language Models (LLMs), DeepSeek 4.1 and GPT 5.6, as baselines. 
Fig.~\ref{fig:token_baseline_top3} presents the accuracy 
comparison of different methods across multiple scenarios.

As shown in Fig.~\ref{fig:token_baseline_top3}, the proposed method achieves the highest accuracy in all representative scenarios. Compared with the baseline models, the proposed method more effectively captures the complementary relationships among visual, geometric, and sensing modalities and adaptively fuses multimodal information according to their varying contributions across different scenarios. As a result, it achieves higher and more stable prediction performance across multiple real-world scenarios.

\section{Conclusion}

In this paper, we proposed a systematic design framework for WFMs to address the requirements of multi-source heterogeneous data fusion, unified multi-task modeling, and continual cross-scenario adaptation in 6G networks. An ISAC foundation model was developed as a case study to validate the proposed framework. Specifically, through a unified data engine, multimodal encoding and fusion, a shared backbone network, and task-specific output heads, heterogeneous modalities such as \textcolor{black}{RGB, GPS, IMU, BBox, LiDAR and Radar} signals were organized into a shared representation space, enabling collaborative modeling of communication, sensing, and environmental information. Furthermore, we designed a stage-wise training pipeline consisting of self-supervised pre-training, task fine-tuning, and dynamic environment alignment, enabling the model to adapt to beam prediction and blockage detection tasks while preserving previously learned knowledge. Finally, extensive simulation results verified the effectiveness and robustness of the proposed method.

\bibliographystyle{IEEEtran}
\bibliography{reference}

\end{document}